\documentclass[final,5p,twocolumn,numbers,sort&compress]{elsarticle}

\usepackage{amsmath,amssymb}
\usepackage{graphicx}
\usepackage{array,booktabs,tabularx,siunitx}
\usepackage[unicode,hidelinks]{hyperref}

\DeclareMathOperator{\col}{col}
\newcolumntype{L}{>{\raggedright\arraybackslash}X}
\newcolumntype{Y}{>{\centering\arraybackslash}X}
\makeatletter
\@ifundefined{Gread@transgroupfalse}{}{%
  \let\Gread@transgrouptrue\Gread@transgroupfalse
}
\makeatother

\ifdefined\pdfsuppressptexinfo\pdfsuppressptexinfo=15\fi
\begin{document}
\AddToHookNext{shipout/before}{\global\advance\hoffset by 9.6bp}
\AddToHookNext{shipout/after}{\global\advance\hoffset by -9.6bp}
\brokenpenalty=10000
\begin{frontmatter}
\title{Cross-Scenario Power System Trajectory Prediction \\ With Hierarchical Neural Structured Differential Equations}

\author[thu]{Weicheng Liu}
\author[thu]{Di Liu}
\author[polyu]{Zhanhe Li}
\author[thu]{Mengkai Hu}
\author[thu]{Chao Lu\corref{cor1}}
\ead{luchao@tsinghua.edu.cn}
\cortext[cor1]{Corresponding author.}

\affiliation[thu]{organization={Department of Electrical Engineering, Tsinghua University},
  city={Beijing}, postcode={100084}, country={China}}
\affiliation[polyu]{organization={Department of Electrical and Electronic Engineering and Research Centre for Grid Modernisation, The Hong Kong Polytechnic University},
  city={Hong~Kong~SAR}, country={China}}

\hypersetup{
  pdftitle={Cross-Scenario Power System Trajectory Prediction With Hierarchical Neural Structured Differential Equations},
  pdfauthor={Weicheng Liu, Di Liu, Zhanhe Li, Mengkai Hu, and Chao Lu}
}

\begin{abstract}
Power system transients vary with renewable output and combinations of contingencies and network topologies. Neural predictors often encode nonlinear device dynamics and scenario-specific electrical coupling jointly, limiting generalization. For cross-scenario prediction from limited data, we propose a hierarchical neural structured differential equation (HNSDE) network based on node--network coupling. Physical-state neural nodes learn nonlinear device responses to electrical excitation across scenarios. An analytical electrical fusion operator senses nodal port characteristics and determines cross-node information propagation from each scenario's power balance. Residual-propagation learning complements multiscenario trajectory supervision to limit long-term accumulation of one-step errors. With fixed neural parameters, HNSDE accurately predicts trajectories for unseen nine-bus topologies and large shifts in generation and load on the Guangdong grid. For these unseen generation and load patterns, the normalized root-mean-square error in electromechanical states is 0.216\%. When all methods use the same small training set per system, HNSDE's relative rotor-angle root-mean-square errors in unseen scenarios are 0.524~mrad (nine-bus system) and 0.394~mrad (Guangdong grid). Across both systems, relative reductions average approximately 94\% versus the graphical deep operator network (\mbox{G-DeepONet}) and 98\% versus the graph neural network coupled with a Fourier neural operator (\mbox{GNN--FNO}). HNSDE screens 1,710 Guangdong contingencies without false alarms or missed detections. Batch prediction of 1,024 trajectories on an A800 yields an approximately 4,759-fold speedup over sequential time-domain simulation.
\end{abstract}

\begin{keyword}
Power system dynamics \sep trajectory prediction \sep neural ordinary
differential equations \sep physics-informed learning \sep generalization.
\end{keyword}
\end{frontmatter}

\section{Introduction}

Post-disturbance trajectories provide the basis for power system transient stability analysis and contingency screening \mbox{\cite{ref:1,ref:2,ref:3,ref:5,ref:8}}. By learning transient evolution from recorded trajectories, neural networks can predict post-contingency responses efficiently \cite{ref:4,ref:10,ref:11}. Renewable output shifts generation and load patterns, while contingencies and topology changes alter the electrical coupling between devices \cite{ref:1,ref:3,ref:6}. A predictor learned from limited trajectories must therefore generalize to new operating and network combinations and remain accurate throughout post-disturbance evolution.

Direct time-series predictors learn mappings from operating conditions to transient responses, enabling rapid prediction of rotor angles and speeds after disturbances \cite{ref:4,ref:10,ref:11}. Incorporating primary frequency control improves frequency trajectory prediction \cite{ref:12}. Probabilistic and latent-state models also support stability assessment and online control \cite{ref:13,ref:14,ref:15}. Mappings learned directly from grid-wide trajectories often combine device dynamics with electrical interactions specific to the operating conditions. Limited training data can cover only a fraction of the possible combinations of operating conditions, contingencies, and topologies, restricting prediction accuracy in unseen scenarios.

To improve generalization across scenarios, graph-based temporal models and neural operators incorporate grid structure into trajectory prediction. Prior work has exploited nodal dependencies \cite{ref:16}, encoded line outages \cite{ref:17}, demonstrated transfer across subgraphs \cite{ref:18}, and integrated spatiotemporal data from multiple sources \cite{ref:19}. Transfer learning and domain adaptation mitigate the effects of shifts in operating conditions \cite{ref:20,ref:21}. Physical priors have also informed dynamic prediction and stability assessment \cite{ref:12,ref:13,ref:22,ref:23,ref:24,ref:25,ref:26} and the modeling of devices and regional equivalents \cite{ref:27,ref:28,ref:30,ref:31}. Related studies have learned inverter dynamics \cite{ref:9} and improved the speed and convergence of simulations that embed neural components \cite{ref:7,ref:29}. Grid topology allows graph neural networks to adjust their message-passing paths. With generic message passing and aggregation, however, the predictor must still learn the electrical interactions along these paths implicitly from system trajectories.

Trajectory predictors for transient stability analysis and contingency screening must generalize across operating conditions, contingencies, and grid topologies. Predictors with generic message-passing architectures often encode nonlinear device dynamics and scenario-specific electrical coupling jointly in their parameters. Even with explicit topology information, their accuracy in unseen scenarios therefore depends on how fully the training data cover these combinations.

To improve cross-scenario trajectory prediction with limited data, we propose a hierarchical neural structured differential equation (HNSDE) network based on the physical coupling between nodes and the grid. The network represents nonlinear device dynamics and electrical interactions between nodes at distinct levels. Physical-state neural nodes learn device dynamics and port characteristics under varying electrical excitation. An analytical electrical fusion operator senses these port characteristics and uses network power balance to determine how information propagates across nodes. Together, the two define the neural differential equations governing system dynamics. As generation, load, or topology changes, the resulting electrical conditions alter how information propagates across nodes. HNSDE can thus predict trajectories in unseen scenarios with all neural network parameters fixed. Residual-propagation learning limits the cumulative effects of one-step fitting errors on subsequent states to maintain long-horizon accuracy. \mbox{The main contributions are as follows.}

\begin{enumerate}
\item We develop physical-state neural nodes to learn device dynamics and port characteristics from limited trajectory data. Each node represents internal dynamics in physical state coordinates and external electrical excitation through terminal voltage. Separate neural mappings for state evolution and instantaneous power exchange reflect their respective physical dependencies. Trajectories from multiple scenarios jointly constrain both mappings, enabling HNSDE to learn how devices respond nonlinearly to different electrical excitations.

\item To improve trajectory prediction under unseen operating conditions and topologies, we develop an analytical electrical fusion operator based on network coupling. The operator senses the electrical characteristics of nodal ports and fuses information across nodes through network power balance. This physically defined propagation rule replaces the interaction mapping learned from data in conventional graph networks. HNSDE can thus capture changes in grid-wide electrical interactions as generation, load, and topology vary, reducing its dependence on the range of scenarios covered during training.

\item To limit error accumulation over long horizons, we develop a residual-propagation learning method that complements multiscenario trajectory supervision. It preserves the magnitude and direction of one-step fitting residuals and propagates them through the locally linearized coupled dynamics to estimate their effects on subsequent states. Training thus penalizes errors that grow over the prediction horizon.
\end{enumerate}

\section{Cross-Scenario Trajectory Prediction}
Cross-scenario trajectory prediction uses records from a limited set of scenarios to predict device states \(X\), bus voltages \(U\), and port powers \(S\) up to time \(T\) in a new scenario. The initial device states \(X_0\) at \(t=0\) and the subsequent operating conditions, faults, and switching actions are given. The electromagnetic, mechanical, and control dynamics \(F\) of the devices interact through the instantaneous electrical balance \(G=0\):
\begin{equation}
  \label{eq:1}
  \dot X = F(X,U,r),\qquad 0 = G(X,U,r;Y).
\end{equation}
Here, \(U\) contains the independent voltage variables for a specified angle reference. The operating inputs \(r\) include device setpoints and static source and load settings. The admittance matrix \(Y\) changes with the fault and switching sequence. The device states and terminal voltages jointly determine the active and reactive powers in \(S\).

For scenario \(\xi\), the initial state and the prescribed time profiles of \(r\) and \(Y\) form the prediction input \(c_\xi\). We write \(c_\xi(t)=\{r_\xi(t),Y_\xi(t)\}\) for the operating inputs and admittance in effect at time \(t\). A predictor \(\mathcal P_W\) with parameters \(W\) maps \(c_\xi\) to a prediction \(\hat{\mathcal T}_\xi\) of the physical trajectory \(\mathcal T_\xi\):
\begin{equation}
  \label{eq:2}
  \begin{aligned}
    \hat{\mathcal T}_\xi &= \mathcal P_W(c_\xi),\\
    c_\xi &= \{X_{0,\xi},r_\xi(t),Y_\xi(t)\},\\
    \mathcal T_\xi &= \{X_\xi(t),U_\xi(t),S_\xi(t)\}_{0\leq t\leq T}.
  \end{aligned}
\end{equation}
The training set \(\mathcal D=\{c_d,\mathcal T_d^*\}_{d=1}^{D}\) contains \(D\) scenarios and their reference trajectories, marked by a superscript \({}^*\). Changes in generation, load, or topology can alter both the excitation of a device and the response of other devices to its injection. With the neural network parameters \(W\) fixed, the predictor must capture these changing interactions for combinations of operating conditions and topologies absent from the training set.

\section{Physical-State Neural Nodes and Analytical Electrical Fusion Operator in HNSDE}
\begin{figure*}[!t]
  \centering
  \includegraphics[width=\textwidth]{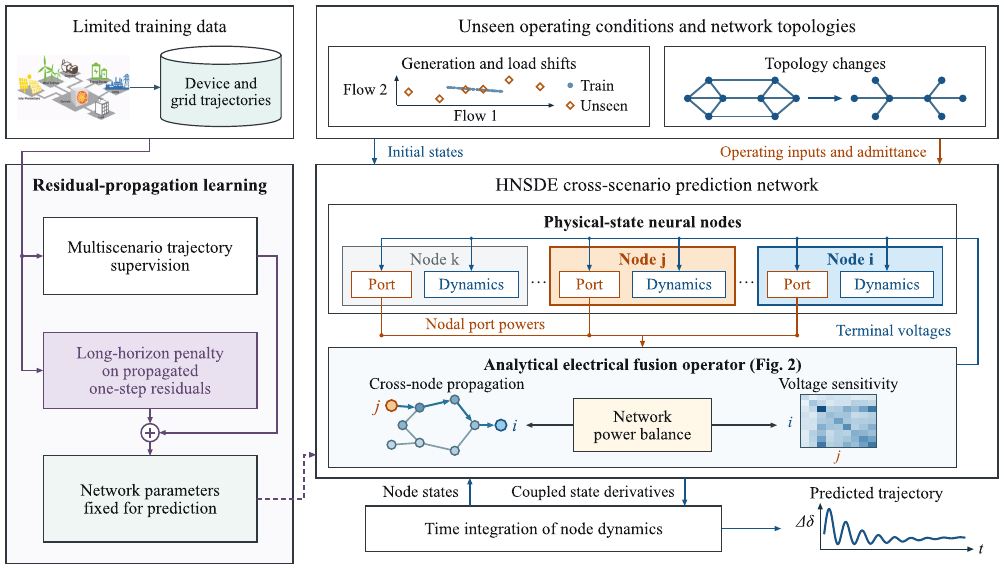}
  \caption{HNSDE cross-scenario prediction network combining
    physical-state neural nodes, an analytical electrical fusion operator,
    and residual-propagation learning.}
  \label{fig:1}
\end{figure*}

HNSDE represents device nonlinearities and scenario-dependent electrical interactions at distinct levels of the predictor in \eqref{eq:2} (Fig.~\ref{fig:1}). Physical-state neural nodes learn device dynamics and port characteristics from a limited set of trajectories under different electrical excitations. The analytical electrical fusion operator uses these port characteristics and the power balance of the target scenario to determine how information propagates among nodes. HNSDE thus predicts how system states evolve under different electrical coupling conditions while keeping the neural network parameters \(W\) fixed.

\subsection{Physical-State Neural Nodes}
Each physical-state neural node describes a device in terms of its internal physical states \(x_i\in\mathbb R^{n_i}\) and receives the electrical excitation of the grid through its terminal voltage. A state that governs subsequent dynamics need not affect instantaneous power at a given voltage. The dynamic and port branches of node \(i\) preserve these distinct physical dependencies under varying electrical excitation.

Let \(u_i=[V_i,\vartheta_i]^{\mathsf T}\) contain the terminal voltage magnitude and angle, and let \(r_i\) denote the operating reference. The local electrical frame gives the features \(\tilde x_i,\tilde u_i\). A fixed embedding \(E_i\in\mathbb R^{m\times n_i}\) forms the common state features \(h_i\), from which \(C_i\) selects the port features \(h_i^p\). Here, \(m\) is the common embedding dimension, and \(\theta_i,\phi_i\) are the dynamic and port parameters, respectively. The dynamic branch \(f_{\theta_i}\) uses the full features to determine \(\dot x_i\). The port branch \(g_{\phi_i}\) uses the selected features to obtain \(s_i=[P_i,Q_i]^{\mathsf T}\). The node relations are
\begin{equation}
  \label{eq:3}
  \begin{aligned}
    h_i &= E_i\tilde x_i,\qquad h_i^p=C_i h_i,\\
    \dot x_i &= E_i^{\mathsf T} f_{\theta_i}(h_i,\tilde u_i,r_i),\\
    s_i &= g_{\phi_i}(h_i^p,\tilde u_i).
  \end{aligned}
\end{equation}
The local reference applies to the input features. In \eqref{eq:3}, the embedding satisfies \(E_i^{\mathsf T}E_i=I_{n_i}\), where \(I_{n_i}\) is the identity matrix for the \(n_i\) physical states. Projecting the dynamic branch output with \(E_i^{\mathsf T}\) gives the derivative of the physical state \(x_i\). The device's electrical relations determine its local reference. For example, a synchronous machine can use the terminal-voltage angle relative to the rotor, and a converter can express currents in a terminal-voltage-oriented frame. Records from different scenarios then constrain the same dynamic and port functions in consistent device coordinates.

For an internal state \(x_i^c\) that has no direct effect on port power, \(C_i\) enforces \(\partial s_i/\partial x_i^c=0\) at fixed terminal voltage. Its effect on power must pass through the device dynamics. For example, the converter port in Table~\ref{tab:1} uses output currents, whereas the dynamic branch also uses the controller states governing their evolution. Even when control variables and power covary in the limited training records, the port branch cannot fit this correlation as a direct dependence.

\begin{table*}[!t]
  \centering
  \caption{Physical-state dependencies of neural branches}
  \label{tab:1}
  \footnotesize
  \begin{tabularx}{\textwidth}{@{} l
      >{\hsize=1.2\hsize\linewidth=\hsize}L
      >{\hsize=.8\hsize\linewidth=\hsize}L @{}}
    \toprule
    {Device} & {Dynamic states} & {Terminal states}\\
    \midrule
    Synchronous generator & Rotor angle and speed, transient and subtransient electromotive forces,
         excitation, governor, and power system stabilizer states
       & \(\delta,e'_d,e'_q,e''_d,e''_q\)\\
    Converter & Output currents, voltage-filter and current-control states
       & Output currents \(i_p,i_q\)\\
    Motor & Internal voltage \(E_m\angle\delta_m\), slip \(s\)
       & \(E_m,\delta_m\)\\
    \bottomrule
  \end{tabularx}
  \par\smallskip
  \begin{minipage}{\linewidth}
    Both branches also receive terminal voltage. Dynamic branches
    additionally take operating inputs.
  \end{minipage}
\end{table*}

\subsection{Analytical Electrical Fusion Operator}
The analytical electrical fusion operator determines interactions among nodes by incorporating their port characteristics into the network power balance of the current scenario. Under \(c=c_\xi(t)\), let \(V,\vartheta\) denote bus-voltage magnitudes and angles in the common reference frame, \(v=V\odot e^{\mathrm{j}\vartheta}\) the voltage phasors, and \(\mathrm{j}\) the imaginary unit. The network powers \(H_Y\) follow from \(v\) and the currents \(Yv\) and balance the nodal powers \(S_\Phi\) from \eqref{eq:3} and static injections \(S_{\mathrm{st}}\):
\begin{equation}
  \label{eq:4}
  \begin{aligned}
    &H_Y(U) = \col\bigl(\operatorname{Re}\{v\odot(Yv)^*\},
                        \operatorname{Im}\{v\odot(Yv)^*\}\bigr),\\
    &\begin{aligned}[t]
      R_\Phi(U,X;c) &= \mathcal A S_\Phi(X,U)\\
                    &\quad {}+S_{\mathrm{st}}(U,r)-H_Y(U)=0.
    \end{aligned}
  \end{aligned}
\end{equation}
Here, \(\odot\) denotes elementwise multiplication, \((Yv)^*\) the conjugate current, and \(\col\) vertical concatenation. The matrix \(\mathcal A\) aggregates device powers at their buses, and \(\Phi=\{\phi_i\}\) collects the port parameters. At a solution with nonsingular \(R_U=\partial R_\Phi/\partial U\) in independent voltage coordinates, \eqref{eq:4} locally defines \(U=\Gamma_\Phi(X;c)\). Forward evaluation solves the equivalent current balance, reevaluating neural port injections as voltages change. The voltage Jacobian thus accounts for both the network and the voltage dependence of the learned ports.

\begingroup\interlinepenalty=10000\predisplaypenalty=10000 Each node receives the voltage at its assigned bus. Stacking the physical derivatives from \eqref{eq:3} in \(F_\Theta\), where \(\Theta=\{\theta_i\}\), gives the prediction dynamics
\begin{equation}
  \label{eq:5}
  \dot X = \mathcal F_W(X;c)
         = F_\Theta\bigl(X,\Gamma_\Phi(X;c),r\bigr).
\end{equation}\endgroup
In \eqref{eq:5}, the neural network parameters \(W=\{\Theta,\Phi\}\) are shared across scenarios, whereas the voltage feedback \(\Gamma_\Phi(X;c)\) depends on the current state and electrical conditions. This voltage feedback determines how the influence of a local disturbance on other nodes varies across scenarios.

\begin{figure}[!t]
  \centering
  \includegraphics[width=\columnwidth]{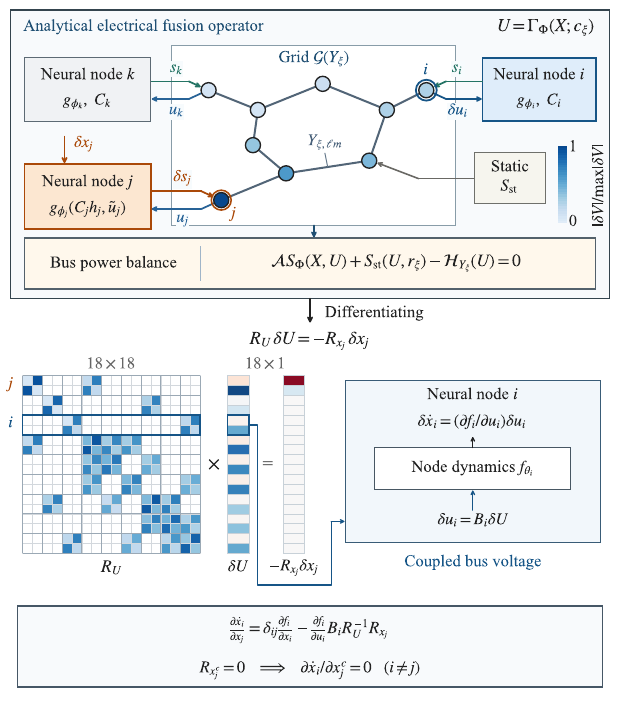}
  \caption{Cross-node electrical sensing and sensitivity propagation in the analytical electrical fusion operator. Colors indicate normalized changes in voltage magnitude due to a state perturbation at node \(j\). The matrix schematic groups the two balance equations and voltage components by bus. Implicit differentiation shows how the perturbation affects the dynamics of node \(i\) through its terminal voltage.}
  \label{fig:2}
\end{figure}

The influence of node \(j\) on node \(i\) can be read from the sensitivity of \(\dot x_i\) to \(x_j\) (Fig.~\ref{fig:2}). Let \(f_i\) denote the dynamics of node \(i\) in physical coordinates. The matrix \(B_i\) selects its terminal voltage from \(U\). We write \(R_{x_j}=\partial R_\Phi/\partial x_j\). Implicit differentiation of \eqref{eq:4} at fixed conditions and substitution into \eqref{eq:5} give
\begin{equation}
  \label{eq:6}
  \frac{\partial\dot x_i}{\partial x_j}
    = \delta_{ij}\frac{\partial f_i}{\partial x_i}
      - \frac{\partial f_i}{\partial u_i}B_iR_U^{-1}R_{x_j}.
\end{equation}
The Kronecker delta \(\delta_{ij}\) restricts the first term to the node itself. For \(i\ne j\), the second term in \eqref{eq:6} describes electrical propagation from node \(j\) to node \(i\). The factor \(R_{x_j}\) relates a local state perturbation to a change in injection, and \(-R_U^{-1}R_{x_j}\) gives the resulting voltage sensitivity throughout the network. At node \(i\), \(B_i\) selects the terminal-voltage change and \(\partial f_i/\partial u_i\) converts it into a change in the state derivative.

Propagation thus depends on both network topology and operating point. The nine-bus example in Fig.~\ref{fig:2} illustrates how a disturbance can affect a nonadjacent node. Even at fixed topology, redistributing generation and load can change the port operating points and sensitivities, altering the strength of the interactions among nodes.

Physical dependencies within a device also restrict propagation. A control state \(x_j^c\) excluded from the port function in \eqref{eq:3} has no direct effect on injection, so the corresponding column \(R_{x_j^c}\) in \eqref{eq:6} vanishes. Even for adjacent nodes, this state can affect the other node only through local dynamics that change the port injection.

Graph predictors can adapt message paths to the network topology \cite{ref:16,ref:17,ref:18,ref:19}. With generic message passing or attention, the interactions among nodes are typically learned from system trajectories together with device nonlinearities. In HNSDE, the physical-state neural nodes learn device dynamics and port characteristics. The analytical electrical fusion operator determines the interactions in \eqref{eq:6} from these characteristics and the power balance of the target scenario. The predictor can thus determine the system-wide effect of a local disturbance from the electrical conditions of the target scenario, reducing its reliance on the coverage of the training data.

\subsection{Continuous Trajectory Prediction Across Scenarios}
Starting from \(\hat X_\xi(0)=X_{0,\xi}\), the predictor integrates \eqref{eq:5} under the prevailing conditions \(c_\xi(t)\) between successive known events \(t_e\) and \(t_{e+1}\). For \(t\in[t_e,t_{e+1})\), the resulting trajectories are
\begin{equation}
  \label{eq:7}
  \begin{aligned}
    \hat X_\xi(t) &= \hat X_\xi(t_e^+) +
       \int_{t_e}^{t}\mathcal F_W\bigl(\hat X_\xi(\tau);c_\xi(\tau)\bigr)
       \,\mathrm d\tau,\\
    \hat U_\xi(t) &= \Gamma_\Phi\bigl(\hat X_\xi(t);c_\xi(t)\bigr),\\
    \hat S_\xi(t) &= S_\Phi\bigl(\hat X_\xi(t),\hat U_\xi(t)\bigr).
  \end{aligned}
\end{equation}
The output map \(h_c\) extracts the required responses from the predicted trajectories in \eqref{eq:7} by selecting physical states, transforming coordinates, and evaluating network quantities. At a network fault or line switching event, the device states satisfy \(\hat X_\xi(t_e^+)=\hat X_\xi(t_e^-)\), while the analytical electrical fusion operator updates the interactions among nodes under \(c_\xi(t_e^+)\). HNSDE thus predicts the subsequent trajectory under the new coupling conditions even for combinations of operating conditions and topologies absent from training.

\section{Residual-Propagation Learning\texorpdfstring{\newline}{ }for Long-Horizon Prediction}
\label{sec:training}
Equation~\eqref{eq:6} describes electrical interactions among nodes at a given instant. Long-horizon prediction accuracy also depends on how local fitting errors propagate over time. One-step errors of similar magnitude can have markedly different cumulative effects. Residual-propagation learning estimates the cumulative effect of signed one-step residuals through the locally linearized dynamics. A penalty on this estimate complements direct supervision of trajectories across scenarios.

\subsection{Multiscenario Trajectory Supervision}
The neural network parameters \(W=\{\Theta,\Phi\}\) are trained across scenarios with a local-response loss \(\mathcal L_{\mathrm{loc}}\), a system-prediction loss \(\mathcal L_{\mathrm{sys}}\), and a residual-propagation loss \(\mathcal L_{\mathrm{rp}}\):
\begin{equation}
  \label{eq:8}
  \mathcal L(W) = \alpha\mathcal L_{\mathrm{loc}}
    + \beta\mathcal L_{\mathrm{sys}} + \gamma\mathcal L_{\mathrm{rp}}.
\end{equation}
The weights \(\alpha,\beta,\gamma\) vary with the training stage. The losses \(\ell_x,\ell_s,\ell_X,\ell_U\) below are mean absolute errors over valid variables and sampled times, normalized by fixed training-set scales.

For node \(i\) in training record \(d\), the dynamic branch evolves from the initial state of a sampled window under recorded terminal voltages and operating inputs. This gives the local trajectory \(\hat x_{i,d}^{\mathrm{loc}}\). The port branch evaluates \(\hat s_{i,d}^{\mathrm{loc}}\) at the recorded states and voltages. Averaging over records and nodes gives
\begin{equation}
  \label{eq:9}
  \begin{aligned}
    \mathcal L_{\mathrm{loc}} &=
      \mathbb E_{\mathcal D,i}\bigl[\ell_x(\hat x_{i,d}^{\mathrm{loc}},x_{i,d}^*)\\
      &\qquad {}+\lambda_s\ell_s(\hat s_{i,d}^{\mathrm{loc}},s_{i,d}^*)\bigr].
  \end{aligned}
\end{equation}
The weight \(\lambda_s\) balances the two errors. Evaluating the port at recorded states separates instantaneous power errors from state errors accumulated during local integration. Different scenarios supply different terminal-voltage excitations for the same device, allowing their local records to constrain a common pair of dynamic and port functions.

In coupled prediction, the predicted states of all nodes determine voltage feedback through \eqref{eq:4}. From each training window's initial state, \eqref{eq:7} generates \(\hat X_d,\hat U_d\) under the recorded conditions. The system loss measures trajectory errors and can include the residual \(\mathcal R_I\) of the equivalent current balance:
\begin{equation}
  \label{eq:10}
  \begin{aligned}
    \mathcal L_{\mathrm{sys}} &=
      \mathbb E_{\mathcal D}\bigl[\ell_X(\hat X_d,X_d^*)
                                  + \lambda_U\ell_U(\hat U_d,U_d^*)\\
      &\qquad {}+\lambda_R\|\mathcal R_I(\hat U_d,\hat X_d;c_d)\|_{I,1}\bigr].
  \end{aligned}
\end{equation}
The weights \(\lambda_U,\lambda_R\) apply to the voltage error and the mismatch remaining after a finite number of electrical iterations. The norm \(\|\cdot\|_{I,1}\) averages absolute mismatch over valid components using fixed current scales. Extending a training window directly constrains a longer nonlinear trajectory but requires additional coupled electrical solutions and a longer sequence of gradient evaluations. Residual-propagation learning supplements these finite windows with an estimate of error accumulation based on the local dynamics along the recorded trajectory.

\subsection{Residual-Propagation Learning\texorpdfstring{\newline}{ }at the Device and System Levels}
\label{sec:residual-propagation}
\begin{figure}[!t]
  \centering
  \includegraphics[width=\columnwidth]{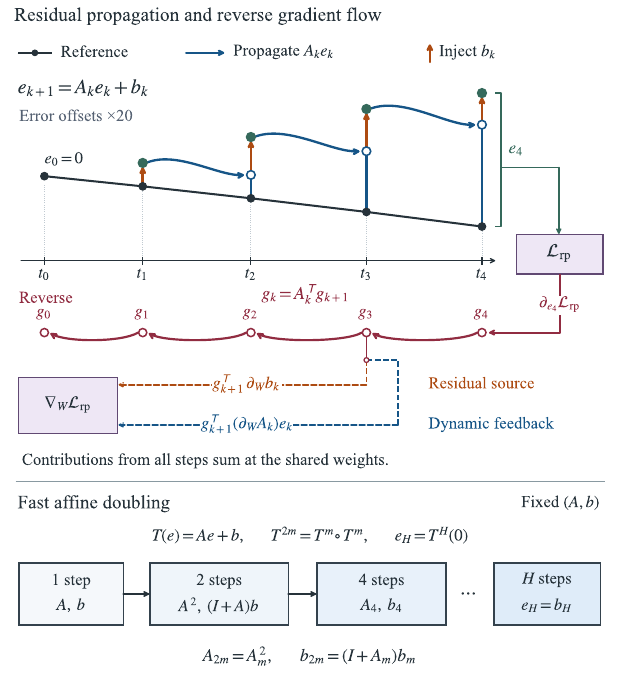}
  \caption{Residual-propagation learning and fast affine doubling. Error offsets are magnified 20 times in the four-step governor example from the nine-bus system. Blue and orange arrows denote propagation of accumulated errors and injection of one-step residuals, respectively. Dark red arrows indicate backpropagation of \(g_k=\nabla_{e_k}\mathcal L_{\mathrm{rp}}\).}
  \label{fig:3}
\end{figure}

To estimate how a fitting error affects subsequent states, consider two recorded, normalized device states \(z^*,z_+^*\) separated by a step \(h\) within one event interval. Let \(f\) be the neural dynamics in these coordinates and \(\nu^*\) the recorded terminal voltage and operating inputs. A step from \(z^*\) gives the signed residual \(b\) relative to \(z_+^*\). Linearizing the same update with respect to the starting state gives the error propagation matrix \(A\):
\begin{equation}
  \label{eq:11}
  \begin{aligned}
    b &= z^* + hf(z^*,\nu^*) - z_+^*,\\
    A &= I+h\left.\frac{\partial f}{\partial z}\right|_{(z^*,\nu^*)}.
  \end{aligned}
\end{equation}
At this recorded point, we hold \(A\) and \(b\) fixed and set \(e_0=0\). The recurrence \(e_{j+1}=Ae_j+b\) propagates the preceding error and adds the same one-step residual (Fig.~\ref{fig:3}). After two steps, \(e_2=Ab+b\), so \(Ab\) can reinforce or partially cancel \(b\). For depth \(H\) and \(n_z\) valid states, the resulting terminal error gives
\begin{equation}
  \label{eq:12}
  \begin{aligned}
    e_H &= \sum_{j=0}^{H-1} A^j b,\\
    \mathcal L_{\mathrm{rp}} &= \mathbb E_{\mathcal D}
                               \bigl[\|e_H\|_1/n_z\bigr].
  \end{aligned}
\end{equation}

Equation~\eqref{eq:12} can penalize residuals of equal magnitude differently. For a left eigenvector of \(A\) with eigenvalue \(\lambda\), the projection of \(e_H\) is \(\sum_{j=0}^{H-1}\lambda^j\) times that of \(b\). Accumulation thus depends on which modes the residual excites. Differentiating through both \(b\) and \(A\) (Fig.~\ref{fig:3}) constrains the one-step fit and the local dynamics that govern error propagation.

At the device level, fixing \(A,b\) allows repeated use of the function value and Jacobian at the recorded point. With the affine map \(T(e)=Ae+b\), doubling and composition (Fig.~\ref{fig:3}) give \(T^H(0)\) in \(O(\log H)\) sequential layers of affine operations while preserving gradients through both quantities.

At the system level, the normalized dynamics \(f_{\mathrm{sys}}\) in \eqref{eq:5} include the interactions in \eqref{eq:6}. A fitting error at one node can therefore affect subsequent states of other nodes. We evaluate the continuous-time system Jacobian \(J_0\) at the start of each window and hold it fixed within that window. For step sizes \(h_j\) and residuals \(b_j\), the recurrence becomes \(e_{j+1}=(I+h_jJ_0)e_j+b_j\), with \(e_0=0\) and the terminal penalty in \eqref{eq:12}.

In intervals of rapidly varying residuals, such as immediately after fault clearing, we evaluate \(b_j=z_j^*+h_j f_{\mathrm{sys}}(z_j^*)-z_{j+1}^*\) at successive normalized system states \(z_j^*\) under the recorded conditions. During smoother recovery, we reuse the initial residual per unit time, giving a constant residual for equal steps. A single linearization per window thus captures the coupled propagation of residuals whose sources may vary over the transient. Gradients propagate through the error recurrence without a full nonlinear rollout.

Local records from multiple scenarios first train the physical-state neural nodes to reproduce device dynamics and port characteristics. Subsequent stages retain local supervision and use the weights in \eqref{eq:8} to control the emphasis on long-horizon accuracy. The residual-propagation term combines the normalized device and system penalties in \eqref{eq:12} as a weighted sum. System trajectory supervision in \eqref{eq:10} directly constrains the nonlinear response during limiter activation, release, and recovery. Validation trajectories guide the choice of weights, window lengths, and propagation depths. Local linearization applies only to residual propagation during training. Prediction in the target scenario follows the nonlinear dynamics in \eqref{eq:7}.

\section{Case Studies}

We evaluate cross-scenario trajectory prediction with limited coverage of operating conditions and contingencies on a modified nine-bus prototype and the Guangdong grid (Table~\ref{tab:2}). ANDES time-domain simulations \cite{ref:32} provide the reference trajectories. Independent perturbations of electromagnetic, mechanical, and control states supplement the event records to broaden the range of local device excitations. Each event and its derived trajectories remain in one subset. Reference trajectories are recorded at a nominal interval of 10~ms.

\begin{table*}[!t]
  \centering
  \caption{Test systems and basic data settings}
  \label{tab:2}
  \footnotesize
  \begin{tabularx}{\textwidth}{@{}LYY@{}}
    \toprule
    {Item} & {Nine-bus} & {Guangdong}\\
    \midrule
    Buses                                 & 9             & 83\\
    Dynamic devices                       & 2 SG + 1 IBR  & 19 SG + 6 IM + 1 IBR\\
    Physical states                       & 34            & 356\\
    Complete-event training trajectories  & 124           & 110\\
    State-excitation training trajectories & 76            & 112\\
    Validation trajectories               & 34            & 54\\
    Held-out test events                  & 18            & 12\\
    Unseen test events                    & 8             & 12\\
    Horizon / output interval             & 20~s / 10~ms  & 20~s / 10~ms\\
    \bottomrule
  \end{tabularx}
  \par\smallskip
  \begin{minipage}{\linewidth}
    SG denotes synchronous generator, IM denotes induction motor, and
    IBR denotes inverter-based resource.
  \end{minipage}
\end{table*}

The graphical deep operator network (\mbox{G-DeepONet}) \cite{ref:17} and the graph neural network coupled with a Fourier neural operator (\mbox{GNN--FNO}) \cite{ref:19} use initial device states and net active and reactive power injections at each bus as node features. In Sections 5.1--5.3, the methods predict the next 20~s from the device states at fault clearing under the specified operating conditions and postfault topology. In the main cross-scenario comparison, all three methods share the same 200 prototype and 222 Guangdong training records, with trained parameters held fixed during testing. Both operators predict synchronous-generator rotor angles and speeds, whereas neither outputs bus-voltage magnitudes, port powers, or device control variables. We therefore evaluate electromechanical state errors using relative rotor angles and speeds.

Each neural node combines a least-squares-initialized affine term and a multilayer perceptron in each of its dynamic and port mappings. The perceptrons use two hidden layers of 32 units each and sigmoid linear unit (SiLU) activations. Both mappings are trained jointly under the device- and system-level objectives in Section~\ref{sec:training}. For trajectory prediction and mechanism analysis, HNSDE uses double precision and explicit first-order state updates with a nominal 10-ms step aligned with event instants. The electrical-balance tolerance is \(10^{-8}\). Timing tests for loss and gradient evaluation and for batch prediction use an NVIDIA A800 graphics processing unit (GPU).

We use normalized root-mean-square error (NRMSE) \cite{ref:metric} to compare states with different units. For state \(q\) in trajectory \(d\), \(\hat q_d(t_k)\) and \(q_d^*(t_k)\) denote predicted and reference values at time \(t_k\), with \(N_{t,d}\) samples in the trajectory. We fix the scale \(s_q\) using the standard deviation of \(q\) in the training data. Equation~\eqref{eq:13} combines the state errors \(e_{d,q}\) by their root mean square over \(\mathcal Q\) and averages over \(N_c\) trajectories to obtain \(E_{\mathcal Q}\):
\begin{equation}
  \label{eq:13}
  \begin{aligned}
    e_{d,q} &= \frac{100}{s_q}
      \sqrt{\frac{1}{N_{t,d}}\sum_{k=0}^{N_{t,d}-1}
        \bigl(\hat q_d(t_k)-q_d^*(t_k)\bigr)^2},\\
    E_{\mathcal Q} &= \frac{1}{N_c}\sum_{d=1}^{N_c}
      \sqrt{\frac{1}{|\mathcal Q|}\sum_{q\in\mathcal Q} e_{d,q}^2}.
  \end{aligned}
\end{equation}
Ablations cover all active physical states. In the limited-data tests, we also report the root-mean-square error (RMSE) of relative rotor angle in mrad and of relative speed in per unit (pu). The reference generators are at bus~1 in the prototype and bus~22 in the Guangdong grid. We report terminal voltage and port power errors in pu. For each corridor, $\Delta P$ is the change in active power from its prefault value, in MW.

\subsection{System Trajectory Prediction Under Unseen Scenarios}

\begin{figure*}[!t]
  \centering
  \includegraphics[width=\textwidth]{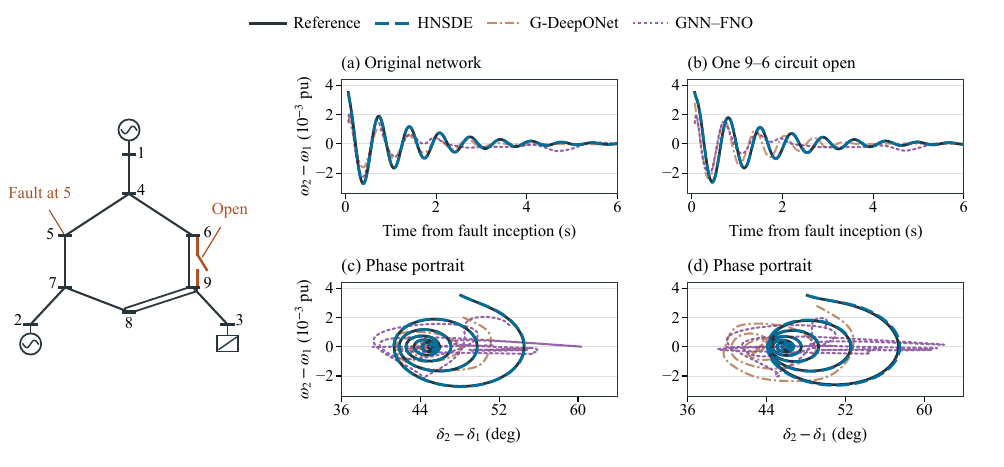}
  \caption{Fixed-parameter predictions for the original network and with one 9--6 circuit open. Both start from the same state at fault clearing, 64.25~ms after fault inception. Panels (a) and (b) show relative speed and (c) and (d) the corresponding phase portraits. Out-of-range baseline segments are omitted.}
  \label{fig:4}
\end{figure*}

To isolate the effect of an unseen topology change, we compare predictions for the intact prototype and for an outage of one circuit on corridor~\mbox{9--6} (Fig.~\ref{fig:4}). Both cases start from identical device states at the clearing of a 64.25-ms fault at bus~5. Only the postfault connection of corridor~\mbox{9--6} changes. The neural network parameters are identical in both cases.

The outage changes the amplitude and decay of relative speed oscillations and shifts the equilibrium to which the phase trajectory converges (Fig.~\ref{fig:4}). \mbox{G-DeepONet} and \mbox{GNN--FNO} learn interactions primarily from training trajectories. After the outage, their predicted phase trajectories deviate from the new equilibrium. In HNSDE, the analytical electrical fusion operator senses nodal port characteristics and uses postfault power balance to determine how a change at one node propagates to others. Starting from the same clearing state, HNSDE accurately predicts the distinct speed oscillations and the convergence of each phase trajectory to its respective equilibrium.

Table~\ref{tab:3} extends the comparison to eight 20-s trajectories with different clearing states and two unseen topologies. The~two~topologies result from tripping one circuit on corridor~\mbox{9--6} alone or one on each of corridors 9--6 and 8--9. The NRMSE for electromechanical states is 1.854\% for HNSDE, compared with 136.918\% for \mbox{G-DeepONet} and 403.453\% for \mbox{GNN--FNO}.

\begin{figure*}[!t]
  \centering
  \includegraphics[width=\textwidth]{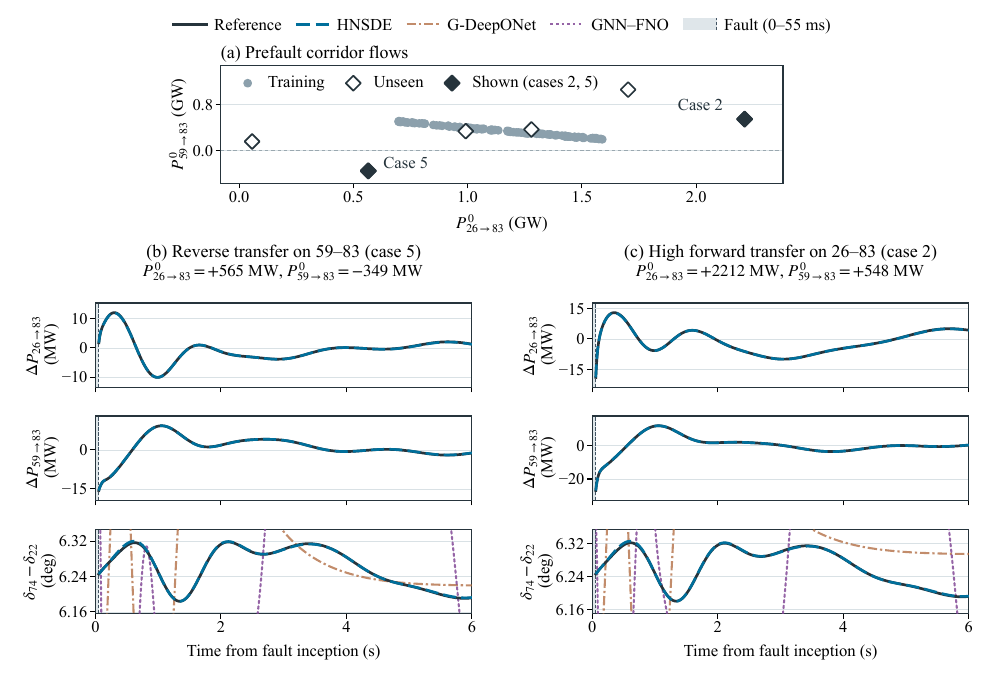}
  \caption{Unseen generation and load patterns on the Guangdong grid. (a) Prefault flows, positive toward bus~83. (b) Reverse transfer on 59--83. (c) High forward transfer on 26--83. Power deviations are relative to prefault values. Prediction starts at fault clearing (55~ms). G-DeepONet and GNN--FNO predictions appear only in the bottom row (relative rotor angle). Out-of-range baseline segments are omitted.}
  \label{fig:5}
\end{figure*}

Even with the topology fixed, redistributing generation and load changes how devices interact. We test the predictor under large shifts and reversals of power flow using six unseen combinations of generation and load in Guangdong. The prefault flows on corridors 26--83 and 59--83 span a much wider range in the test scenarios than in training (Fig.~\ref{fig:5}(a)). On corridor~\mbox{59--83}, for example, training flows range from 199 to 513~MW in the forward direction. Test flows extend from 349~MW in reverse to 1059~MW in the forward direction.

\begin{table*}[!t]
  \centering
  \caption{Electromechanical and electrical prediction errors across scenarios}
  \label{tab:3}
  \footnotesize
  \setlength{\tabcolsep}{3pt}
  \begin{tabular*}{\textwidth}{@{\extracolsep{\fill}} l l
      S[table-format=3.3] S[table-format=1.2e-1] S[table-format=1.2e-1]
      S[table-format=2.3] S[table-format=1.2e-1] S[table-format=1.2e-1] @{}}
    \toprule
    & & \multicolumn{3}{c}{{Nine-bus}}
      & \multicolumn{3}{c}{{Guangdong}}\\
    \cmidrule(lr){3-5}\cmidrule(l){6-8}
    {Test set} & {Method} &
      {\shortstack{{Electromech.}\\{NRMSE (\%)}}} &
      {\shortstack{{V RMSE}\\{(pu)}}} &
      {\shortstack{{P/Q RMSE}\\{(pu)}}} &
      {\shortstack{{Electromech.}\\{NRMSE (\%)}}} &
      {\shortstack{{V RMSE}\\{(pu)}}} &
      {\shortstack{{P/Q RMSE}\\{(pu)}}}\\
    \midrule
    Held-out & HNSDE   & 0.945   & 8.56e-5     & 6.55e-4
                          & 1.195   & 1.82e-5     & 1.85e-3\\
             & \mbox{G-DeepONet} & 88.174 & {\(\times\)} & {\(\times\)}
                          & 31.206 & {\(\times\)} & {\(\times\)}\\
             & \mbox{GNN--FNO}   & 563.959 & {\(\times\)} & {\(\times\)}
                          & 74.488 & {\(\times\)} & {\(\times\)}\\
    \addlinespace
    Unseen   & HNSDE   & 1.854   & 1.49e-4     & 8.02e-4
                          & 0.216   & 4.44e-6     & 5.16e-4\\
             & \mbox{G-DeepONet} & 136.918 & {\(\times\)} & {\(\times\)}
                          & 18.565 & {\(\times\)} & {\(\times\)}\\
             & \mbox{GNN--FNO}   & 403.453 & {\(\times\)} & {\(\times\)}
                          & 18.567 & {\(\times\)} & {\(\times\)}\\
    \bottomrule
  \end{tabular*}
  \par\smallskip
  \begin{minipage}{\linewidth}
    The values are 20-s post-clearing mean errors.
    Electromechanical NRMSE is evaluated over the electromechanical variables
    predicted in common by all compared methods.
    The symbol \(\times\) marks outputs the model does not predict.
  \end{minipage}
\end{table*}

Under both reverse and high forward transfers in Fig.~\ref{fig:5}(b) and (c), HNSDE reproduces the active-power deviations from prefault values on corridors 26--83 and 59--83 together with the relative rotor-angle swings. \mbox{G-DeepONet} and \mbox{GNN--FNO} must extrapolate the relationships learned over the forward-flow training range. Both distort the rotor-angle swings in these two regimes.

Across the 12 trajectories spanning six unseen generation and load patterns and two fault durations (Table~\ref{tab:3}), HNSDE achieves mean terminal voltage and port P/Q RMSEs of \(\text{4.44}\,\mathord{\times}\,\text{10}^{-\text{6}}\) and \(\text{5.16}\,\mathord{\times}\,\text{10}^{-\text{4}}\)~pu. Its electromechanical state NRMSE is only 0.216\%, compared with 18.565\% for \mbox{G-DeepONet} and 18.567\% for \mbox{GNN--FNO}. Redistributing generation and load changes how nodes interact electrically. The analytical electrical fusion operator determines the cross-node interactions in \eqref{eq:6} from nodal port characteristics and the new power balance. With its parameters unchanged, HNSDE thus accurately predicts both corridor power and generator electromechanical responses after large shifts in power flow.

\subsection{Cross-Scenario Prediction With Limited Training Data}

\begin{figure*}[!t]
  \centering
  \includegraphics[width=\textwidth]{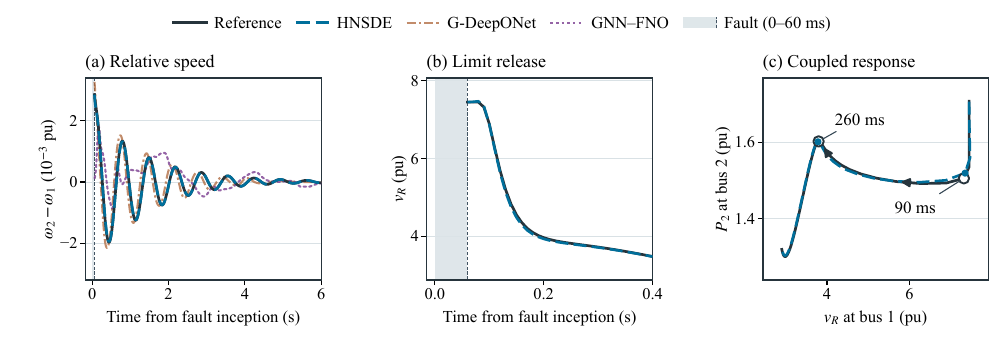}
  \caption{Predictions from 42 training trajectories. (a) Relative speed. (b) Release of the excitation limit at bus~1. (c) Active power of the generator at bus~2 versus the excitation regulator output at bus~1. Markers indicate the first sample after limit release and the first power peak during recovery. Times are measured from fault inception. Prediction starts at clearing (60~ms). G-DeepONet and GNN--FNO predictions appear only in (a).}
  \label{fig:6}
\end{figure*}

To evaluate generalization from limited data, we train all three predictors on the same 42 prototype trajectories and the same 68 Guangdong trajectories. With parameters fixed, we test 18 held-out faults and 8 cases with unseen topologies on the prototype, and 12 held-out faults and 12 cases spanning six unseen generation and load combinations in Guangdong (Fig.~\ref{fig:6}~and~Table~\ref{tab:4}).

Fig.~\ref{fig:6} shows a 60-ms fault at bus~5 of the prototype with one circuit of line~\mbox{9--6} tripped at clearing. The 42 training trajectories include neither a fault at bus~5 nor this outage. \mbox{G-DeepONet} overestimates the first swing in relative speed, and \mbox{GNN--FNO} distorts the subsequent oscillations. HNSDE tracks the oscillations and their decay (Fig.~\ref{fig:6}(a)). In both the reference and the HNSDE prediction, the bus-1 generator has left its excitation limit by 90~ms after fault inception, and the active power of the bus-2 generator reaches its first recovery peak at 260~ms. The predicted trajectory thus preserves the timing of nonlinear control switching in one machine relative to power recovery in another (Fig.~\ref{fig:6}(b) and (c)).

\begin{table*}[!t]
  \centering
  \caption{Prediction of relative generator motion with limited training trajectories}
  \label{tab:4}
  \footnotesize
  \begin{tabular*}{\textwidth}{@{\extracolsep{\fill}}
      l l c *{4}{S[table-format=3.3]} @{}}
    \toprule
    & & & \multicolumn{2}{c}{{Relative-angle RMSE (mrad)}}
        & \multicolumn{2}{c}{{Relative-speed RMSE (\(10^{-6}\) pu)}}\\
    \cmidrule(lr){4-5}\cmidrule(l){6-7}
    {System} & {Method} & {Training records}
      & {{Held-out}} & {{Unseen}}
      & {{Held-out}} & {{Unseen}}\\
    \midrule
    Nine-bus  & HNSDE   & 42 & 0.298   & 0.524   & 6.353   & 10.260\\
              & \mbox{G-DeepONet} & 42 & 33.558 & 32.125 & 97.909 & 218.170 \\
              & \mbox{GNN--FNO}   & 42 & 146.836 & 120.502 & 301.928 & 308.858 \\
    \addlinespace
    Guangdong & HNSDE   & 68 & 0.749   & 0.394   & 3.353   & 0.743\\
              & \mbox{G-DeepONet} & 68 & 9.213 & 3.806 & 47.010 & 13.067 \\
              & \mbox{GNN--FNO}   & 68 & 94.741 & 12.070 & 58.101 & 7.401 \\
    \bottomrule
  \end{tabular*}
\end{table*}

In Table~\ref{tab:4}, HNSDE yields relative rotor-angle RMSEs of 0.298 and 0.749~mrad on held-out faults in the prototype and Guangdong systems, respectively, more than an order of magnitude below those of both direct predictors. \mbox{The errors are 0.524~mrad} for unseen prototype topologies and 0.394~mrad for unseen generation and load combinations in Guangdong. Averaged over the two systems, the respective reductions for unseen scenarios are about 94\% relative to \mbox{G-DeepONet} and 98\% relative to \mbox{GNN--FNO}. Each system trajectory supplies local responses under different excitations to multiple physical-state neural nodes. The analytical electrical fusion operator determines how nodes interact from power balance in the target scenario. This reduces the need to learn interactions for each combination of generation, load, and topology, allowing HNSDE to predict unseen system trajectories accurately even with limited training coverage.

\subsection{Port Input Selection and Residual-Propagation Learning}

To test how the choice of port inputs affects learning from limited data, we compare a port branch using all states with one using \(C_i\) to select the states that directly determine instantaneous power. Both use the same network architecture, 72 prototype training trajectories, and training procedure.

\begin{table}[!t]
  \centering
  \caption{Prediction errors with physical input selection}
  \label{tab:5}
  \footnotesize
  \setlength{\tabcolsep}{2.5pt}
  \begin{tabular*}{\linewidth}{@{\extracolsep{\fill}}
      l S[table-format=1.2e-1] S[table-format=1.2e-1] S[table-format=1.3] @{}}
    \toprule
    {Terminal inputs} &
      {\shortstack{{Port P/Q RMSE}\\(pu)}} &
      {\shortstack{{Voltage RMSE}\\(pu)}} &
      {\shortstack{{State NRMSE}\\(\%)}}\\
    \midrule
    All states        & 1.82e-4 & 1.39e-4 & 1.663\\
    Electrical states & 7.56e-5 & 1.31e-4 & 1.658\\
    \bottomrule
  \end{tabular*}
  \par\smallskip
  \begin{minipage}{\linewidth}
    Results are averaged over 18 held-out events on the prototype system.
    Port P/Q RMSE is evaluated at recorded states, and terminal-voltage
    RMSE and state NRMSE are computed over 20~s of autonomous prediction
    after fault clearing.
  \end{minipage}
\end{table}

Over 18 held-out events (Table~\ref{tab:5}), physical input selection reduces port P/Q RMSE at recorded states by 58.5\%, from \(\text{1.82}\,\mathord{\times}\,\text{10}^{-\text{4}}\) to \(\text{7.56}\,\mathord{\times}\,\text{10}^{-\text{5}}\)~pu. Over 20~s of autonomous prediction, voltage RMSE falls from \(\text{1.39}\,\mathord{\times}\,\text{10}^{-\text{4}}\) to \(\text{1.31}\,\mathord{\times}\,\text{10}^{-\text{4}}\)~pu and state NRMSE from 1.663\% to 1.658\%. The largest gain is in instantaneous power because routing indirect control effects through the dynamic branch in \eqref{eq:3} makes the port branch less sensitive to spurious correlations in limited data.

\begin{table}[!t]
  \centering
  \caption{Long-horizon prediction accuracy and cost of training objectives}
  \label{tab:6}
  \footnotesize
  \setlength{\tabcolsep}{3pt}
  \begin{tabularx}{\linewidth}{@{}L S[table-format=1.3] S[table-format=2.3] S[table-format=3.3] @{}}
    \toprule
    Metric &
      {\shortstack{Local-slice\\training}} &
      {\shortstack{Residual\\propagation}} &
      {\shortstack{Trajectory\\rollout}}\\
    \midrule
    Mean state NRMSE (\%) & 1.865 & 1.132 & 1.146\\
    \addlinespace[2pt]
    Steps per timed pass & {1} & {100} & {100}\\
    Device cost (ms) & 0.136 & 2.685 & 16.453\\
    System cost (ms) & 1.461 & 12.482 & 186.009\\
    \bottomrule
  \end{tabularx}
  \par\smallskip
  \begin{minipage}{\linewidth}
    Mean state NRMSE is evaluated over 356 states and 12 faults for 20~s after clearing. Device and system costs are median times for one forward and backward pass per objective on an A800 GPU with 32 starting points per batch.
  \end{minipage}
\end{table}

\begin{table*}[!t]
  \centering
  \caption{Batch transient stability screening results on the Guangdong grid}
  \label{tab:7}
  \footnotesize
  \sisetup{mode=text,reset-text-series=false}
  \begin{tabular*}{\textwidth}{@{\extracolsep{\fill}}
      l S[table-format=3.3] S[table-format=1.3] S[table-format=2.3]
      *{2}{S[table-format=5.3]} @{}}
    \toprule
    {Method} & {{Accuracy (\%)}} & {{False alarm rate (\%)}} &
      {{Miss rate (\%)}} & {\shortstack{{Time for 1,024 cases}\\{(s)}}} &
      {\shortstack{{Time per case}\\{(ms)}}}\\
    \midrule
    ANDES             & 100.000 & 0.000 & 0.000  & 15126.765 & 14772.231\\
    {HNSDE}  & 100.000 & 0.000 & 0.000
                       & 3.179   & 3.104\\
    \mbox{G-DeepONet}        & 99.298  & 0.119 & 33.333 & 0.163     & 0.159\\
    \mbox{GNN--FNO}          & 98.538  & 0.595 & 50.000 & 1.992     & 1.946\\
    \bottomrule
  \end{tabular*}
  \par\smallskip
  \begin{minipage}{\linewidth}
    Accuracy is calculated over all 1,710 contingencies, the false alarm rate over the 1,680 stable cases, and the miss rate over the 30 unstable cases.
    Runtimes compare batched prediction on an A800 with sequential integration in ANDES for the same 1,024 contingencies.
  \end{minipage}
\end{table*}

\begin{figure}[!t]
  \centering
  \includegraphics[width=\columnwidth]{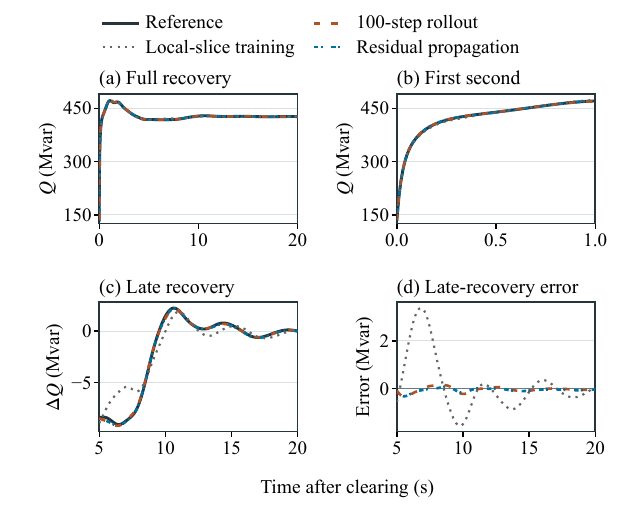}
  \caption{Recovery of reactive power at bus~28 of the Guangdong grid after fault clearing. (a) Full trajectory. (b) Initial recovery. (c) Late recovery relative to the reference value at 20~s. (d) Late-recovery prediction error.}
  \label{fig:7}
\end{figure}

To assess how residual-propagation learning limits error accumulation, we compare local-slice training on short trajectory segments, 100-step residual-propagation learning (Section~\ref{sec:residual-propagation}), and direct 100-step trajectory rollout. All three methods use the same HNSDE architecture for the Guangdong grid and the same training and validation sets listed in Table~\ref{tab:2}. Fig.~\ref{fig:7} shows reactive power recovery for one event. Table~\ref{tab:6} reports 20-s autonomous prediction errors over 12 independent test events and the training cost.

Local-slice training captures the rapid rebound of reactive power at bus~28 in the first second after clearing (Fig.~\ref{fig:7}(a) and (b)). Fitting short segments leaves errors that can accumulate during subsequent oscillations, shifting the peaks in late recovery (5--20~s, Fig.~\ref{fig:7}(c)). Residual-propagation learning retains the magnitude and direction of the fitting residuals and penalizes their cumulative effects estimated from the locally linearized dynamics. This suppresses the late oscillatory errors in Fig.~\ref{fig:7}(d). Over this interval, reactive-power RMSE falls from 1.200~Mvar for local-slice training to 0.094~Mvar for 100-step residual-propagation learning, compared with 0.110~Mvar for direct 100-step rollout.

With a 100-step horizon, residual-propagation learning reduces state NRMSE from 1.865\% for local-slice training to 1.132\%, close to the 1.146\% for direct 100-step rollout. Direct rollout takes 6.13 and 14.90 times as long as residual propagation at the device and system levels, respectively. Residual propagation uses affine doubling at the device level and a single linearization of the coupled dynamics per window at the system level. This yields comparable long-horizon accuracy at lower cost without unrolling the nonlinear system trajectory.

\raggedbottom
\subsection{Application to Batch Transient Stability Screening}

To evaluate cross-scenario prediction for batch transient stability screening on the 83-bus Guangdong grid, we start prediction before fault inception and follow the response through clearing and recovery. All three predictors use a shared contingency dataset for training. The 1,710 test contingencies span unseen operating points, fault locations, and durations. We assess stability from the predicted 20-s trajectories using the same criterion as ANDES. Table~\ref{tab:7} reports screening accuracy and computation time.

\mbox{G-DeepONet} and \mbox{GNN--FNO} learn electrical interactions implicitly from training trajectories, so their generalization depends on the operating points covered in training. Near the stability boundary, the distinction between converging and diverging trajectories is particularly sensitive to such generalization errors. In Table~\ref{tab:7}, the two operators miss 10 and 15 of the 30 unstable contingencies and raise 2 and 10 false alarms, respectively. HNSDE reconstructs interactions among nodes from network power balance at each stage of the disturbance. It distinguishes stable from unstable trajectories with zero false alarms and zero missed detections across all 1,710 test contingencies. HNSDE processes 1,024 contingencies in 3.179~s (3.104~ms per case), a speedup of about 4,759 over sequential integration in ANDES. HNSDE thus combines accurate screening across operating points with efficient batch computation.

\section{Conclusion}

This paper has presented HNSDE for cross-scenario power system trajectory prediction. Through physical-state neural nodes, the network learns how devices respond nonlinearly to different electrical excitations. Its analytical electrical fusion operator senses nodal port characteristics and uses network power balance to determine how information propagates across nodes. This hierarchical representation enables HNSDE to capture system-wide dynamics as generation, load, or topology changes. Residual-propagation learning limits the accumulation of local fitting errors at low computational cost, reducing drift in long-horizon autonomous prediction.

On the nine-bus prototype and the Guangdong grid, the network trained on limited trajectories accurately predicts control switching, electrical quantities, and electromechanical responses under unseen line outages and large shifts or reversals in corridor flows with all neural network parameters fixed. On the Guangdong grid, HNSDE screens 1,710 contingencies with zero false alarms and zero missed detections. In a batch of 1,024 cases, computation takes 3.104~ms per case on average. Future work will consider stochastic fluctuations in renewable generation and load and explore HNSDE for reinforcement learning in stability control and direct methods for transient stability assessment.

\section*{CRediT authorship contribution statement}
\textbf{Weicheng~Liu:} Conceptualization, Data curation, Formal analysis, Investigation, Methodology, Software, Validation, Visualization, Writing -- original draft, Writing -- review \& editing. \textbf{Di~Liu:} Funding acquisition, Visualization, Writing -- review \& editing. \textbf{Zhanhe~Li:} Visualization, Writing -- review \& editing. \textbf{Mengkai~Hu:} Investigation, Writing -- review \& editing. \textbf{Chao~Lu:} Conceptualization, Project administration, Supervision, Writing -- review \& editing.

\section*{Funding}
This work was supported by the National Natural Science Foundation of China under Grant 52407116. The funder had no role in study design, data analysis, manuscript preparation, or the decision to submit the article for publication.

\section*{Declaration of generative AI and AI-assisted technologies in the manuscript preparation process}
The authors used large language models (LLMs) to help improve grammar, refine the language, and develop code. The authors take full responsibility for the content of the \mbox{published article.}

\renewcommand{\bibfont}{\small}
\setlength{\bibsep}{5pt}


\begin{thebibliography}{99}
\frenchspacing
\def\UrlBreaks{\do\/\do\-\do\_}\def\UrlBigBreaks{\do\/}
\interlinepenalty=10000
\tolerance=1600
\emergencystretch=1em
\bibitem{ref:1} Gu Y, Green TC. Power system stability with a high penetration of inverter-based resources. Proc IEEE 2023;111(7):832--53. \href{https://doi.org/10.1109/jproc.2022.3179826}{\mbox{doi:10.1109/}\allowbreak\nolinkurl{jproc.2022.3179826}}.

\bibitem{ref:2} Lara JD, Henriquez-Auba R, Ramasubramanian D, Dhople S, Callaway DS, Sanders S. Revisiting power systems time-domain simulation methods and models. IEEE Trans Power Syst 2024;39(2):2421--37. \href{https://doi.org/10.1109/tpwrs.2023.3303291}{\mbox{doi:10.1109/}\allowbreak\nolinkurl{tpwrs.2023.3303291}}.

\bibitem{ref:3} Hatziargyriou N, Milanovic J, Rahmann C, Ajjarapu V, Canizares C, Erlich I, et al. Definition and classification of power system stability -- revisited \& extended. IEEE Trans Power Syst 2021;36(4):3271--81. \href{https://doi.org/10.1109/tpwrs.2020.3041774}{\mbox{doi:10.1109/}\allowbreak\nolinkurl{tpwrs.2020.3041774}}.

\bibitem{ref:5} Chen Q, Bu S, Wang H, Lei C. Real-time multi-stability risk assessment and visualization of power systems: a graph neural network-based method. IEEE Trans Power Syst 2025;\allowbreak 40(4):2955--68. \href{https://doi.org/10.1109/tpwrs.2024.3524406}{\mbox{doi:10.1109/}\allowbreak\nolinkurl{tpwrs.2024.3524406}}.

\bibitem{ref:8} Zhu L, Hill DJ, Lu C. Hierarchical deep learning machine for power system online transient stability prediction. IEEE Trans Power Syst 2020;35(3):2399--411. \href{https://doi.org/10.1109/tpwrs.2019.2957377}{\mbox{doi:10.1109/}\allowbreak\nolinkurl{tpwrs.2019.2957377}}.

\bibitem{ref:4} Cui W, Yang W, Zhang B. A frequency domain approach to predict power system transients. IEEE Trans Power Syst 2024;39(1):465--77. \href{https://doi.org/10.1109/tpwrs.2023.3259960}{\mbox{doi:10.1109/}\allowbreak\nolinkurl{tpwrs.2023.3259960}}.

\bibitem{ref:10} Ye X, Radovanović A, Milanović JV. The use of machine learning for prediction of post-fault rotor angle trajectories. IEEE Trans Power Syst 2024;39(5):6496--507. \href{https://doi.org/10.1109/tpwrs.2024.3367183}{\mbox{doi:10.1109/}\allowbreak\nolinkurl{tpwrs.2024.3367183}}.

\bibitem{ref:11} Tan B, Zhao J. Bayesian post-fault power system dynamic trajectory prediction. IEEE Trans Power Syst 2025;40(5):3793--805. \href{https://doi.org/10.1109/tpwrs.2025.3534232}{\mbox{doi:10.1109/}\allowbreak\nolinkurl{tpwrs.2025.3534232}}.

\bibitem{ref:6} Hossain MR, Mali P, Paudyal S. Dynamic equivalent of PV-integrated active distribution system using neural networks. IEEE Trans Ind Inform 2025;21(12):9778--89. \href{https://doi.org/10.1109/tii.2025.3606939}{\mbox{doi:10.1109/}\allowbreak\nolinkurl{tii.2025.3606939}}.

\bibitem{ref:12} Wang G, Wang C, Shahidehpour M. Neural network applications in hybrid data-model driven dynamic frequency trajectory prediction for weak-damping power systems. IEEE Trans Power Syst 2024;39(2):3227--39. \href{https://doi.org/10.1109/tpwrs.2023.3304791}{\mbox{doi:10.1109/}\allowbreak\nolinkurl{tpwrs.2023.3304791}}.

\bibitem{ref:13} Ye K, Zhao J, Duan N, Zhang Y. Physics-informed sparse Gaussian process for probabilistic stability analysis of large-scale power system with dynamic PVs and loads. IEEE Trans Power Syst 2023;38(3):2868--79. \href{https://doi.org/10.1109/tpwrs.2022.3188182}{\mbox{doi:10.1109/}\allowbreak\nolinkurl{tpwrs.2022.3188182}}.

\bibitem{ref:14} Ye K, Zhao J, Li H, Gu M. A high computationally efficient parallel partial Gaussian process for large-scale power system probabilistic transient stability assessment. IEEE Trans Power Syst 2024;39(2):4650--60. \href{https://doi.org/10.1109/tpwrs.2023.3320130}{\mbox{doi:10.1109/}\allowbreak\nolinkurl{tpwrs.2023.3320130}}.

\bibitem{ref:15} Zhao T, Yue M, Wang J. Deep-learning-based Koopman modeling for online control synthesis of nonlinear power system transient dynamics. IEEE Trans Ind Inform 2023;19(10):10444--53. \href{https://doi.org/10.1109/tii.2023.3240939}{\mbox{doi:10.1109/}\allowbreak\nolinkurl{tii.2023.3240939}}.

\bibitem{ref:16} Zhao T, Yue M, Wang J. Structure-informed graph learning of networked dependencies for online prediction of power system transient dynamics. IEEE Trans Power Syst 2022;37(6):4885--95. \href{https://doi.org/10.1109/tpwrs.2022.3153328}{\mbox{doi:10.1109/}\allowbreak\nolinkurl{tpwrs.2022.3153328}}.

\bibitem{ref:17} Lu G, Bu S. Real-time contingency screening for converter-dominated power systems: a graphical-DeepONet approach. IEEE Trans Ind Inform 2026;22(2):\allowbreak 845--55. \href{https://doi.org/10.1109/tii.2025.3614102}{\mbox{doi:10.1109/}\allowbreak\nolinkurl{tii.2025.3614102}}.

\bibitem{ref:18} Sun Y, Moya C, Lin G, Yue M. DeepGraphONet: a deep graph operator network to learn and zero-shot transfer the dynamic response of networked systems. IEEE Syst J 2023;17(3):4360--70. \href{https://doi.org/10.1109/jsyst.2023.3298884}{\mbox{doi:10.1109/}\allowbreak\nolinkurl{jsyst.2023.3298884}}.

\bibitem{ref:19} Lu G, Bu S. Online power system dynamic security assessment: a GNN--FNO approach learning from multisource spatial--temporal data. IEEE Trans Ind Inform 2025;21(10):7598--608. \href{https://doi.org/10.1109/tii.2025.3576847}{\mbox{doi:10.1109/}\allowbreak\nolinkurl{tii.2025.3576847}}.

\bibitem{ref:20} Zhang R, Yao W, Shi Z, Ai X, Tang Y, Wen J. Towards multi-scenario power system stability analysis: an unsupervised transfer learning method combining DGAT and data augmentation. IEEE Trans Power Syst 2023;38(6):5367--80. \href{https://doi.org/10.1109/tpwrs.2022.3220569}{\mbox{doi:10.1109/}\allowbreak\nolinkurl{tpwrs.2022.3220569}}.

\bibitem{ref:21} Lu G, Bu S. Adaptive stability contingency screening for operational planning based on domain-adversarial graph neural network. IEEE Trans Power Syst 2024;39(1):1503--16. \href{https://doi.org/10.1109/tpwrs.2023.3262851}{\mbox{doi:10.1109/}\allowbreak\nolinkurl{tpwrs.2023.3262851}}.

\bibitem{ref:22} Misyris GS, Venzke A, Chatzivasileiadis S. Physics-informed neural networks for power systems. In: 2020 IEEE Power \& Energy Society General Meeting (PESGM). 2020. p.~1--5. \href{https://doi.org/10.1109/pesgm41954.2020.9282004}{\mbox{doi:10.1109/}\allowbreak\nolinkurl{pesgm41954.2020.9282004}}.

\bibitem{ref:23} Lu G, Bu S. Online dynamic security assessment: using hybrid physics-guided deep learning models. IEEE Trans Ind Inform 2024;20(11):13190--200. \href{https://doi.org/10.1109/tii.2024.3431584}{\mbox{doi:10.1109/}\allowbreak\nolinkurl{tii.2024.3431584}}.

\bibitem{ref:24} Lu G, Bu S. Advanced probabilistic transient stability assessment for operational planning: a physics-informed graphical learning approach. IEEE Trans Power Syst 2025;40(1):740--52. \href{https://doi.org/10.1109/tpwrs.2024.3406674}{\mbox{doi:10.1109/}\allowbreak\nolinkurl{tpwrs.2024.3406674}}.

\bibitem{ref:25} Shen C, Zuo K, Sun M. Physics-augmented auxiliary learning for power system transient stability assessment. IEEE Trans Ind Inform 2025;21(9):6811--22. \href{https://doi.org/10.1109/tii.2025.3567400}{\mbox{doi:10.1109/}\allowbreak\nolinkurl{tii.2025.3567400}}.

\bibitem{ref:26} Liu J, Liu J, Yan R, Ding T. Deep Lyapunov learning: embedding the Lyapunov stability theory in interpretable neural networks for transient stability assessment. IEEE Trans Power Syst 2024;39(6):7437--40. \href{https://doi.org/10.1109/tpwrs.2024.3455764}{\mbox{doi:10.1109/}\allowbreak\nolinkurl{tpwrs.2024.3455764}}.

\bibitem{ref:27} Xiao T, Chen Y, Huang S, He T, Guan H. Feasibility study of neural ODE and DAE modules for power system dynamic component modeling. IEEE Trans Power Syst 2023;38(3):2666--78. \href{https://doi.org/10.1109/tpwrs.2022.3194570}{\mbox{doi:10.1109/}\allowbreak\nolinkurl{tpwrs.2022.3194570}}.

\bibitem{ref:28} Huang H, Lin Y. Learning to model the dynamics of black-box inverter-based resources with multiple unknown control modes from noisy measurement data. IEEE Trans Smart Grid 2026;17(3):2530--43. \href{https://doi.org/10.1109/tsg.2025.3647551}{\mbox{doi:10.1109/}\allowbreak\nolinkurl{tsg.2025.3647551}}.

\newpage
\bibitem{ref:30} Zhang J, Men Y, Ding L, Lu X, Du W. Gray-box modeling for distribution systems with inverter-based resources: integrating physics-based and data-driven approaches. IEEE Trans Ind Appl 2024;60(4):5490--8. \href{https://doi.org/10.1109/tia.2024.3392710}{\mbox{doi:10.1109/}\allowbreak\nolinkurl{tia.2024.3392710}}.

\bibitem{ref:31} Shen Q, Zhou Y, Zhang Q, Maslennikov S, Luo X, Zhang P. Physics-aware neural dynamic equivalence of power systems. IEEE Trans Power Syst 2024;39(1):2341--4. \href{https://doi.org/10.1109/tpwrs.2023.3328162}{\mbox{doi:10.1109/}\allowbreak\nolinkurl{tpwrs.2023.3328162}}.

\bibitem{ref:9} Men Y, Zhang J, Lu X, Hong T. Artificial intelligence aided black-box modeling of three-phase single-stage photovoltaic inverter systems. IEEE Trans Ind Appl 2025;61(2):3317--28. \href{https://doi.org/10.1109/tia.2025.3532415}{\mbox{doi:10.1109/}\allowbreak\nolinkurl{tia.2025.3532415}}.

\bibitem{ref:7} Bossart M, Lara JD, Roberts C, Henriquez-Auba R, Callaway DS, Hodge BM. Acceleration of power system dynamic simulations using a deep equilibrium layer and neural ODE surrogate. IEEE Trans Energy Convers 2025;40(4):2710--22. \href{https://doi.org/10.1109/tec.2025.3563142}{\mbox{doi:10.1109/}\allowbreak\nolinkurl{tec.2025.3563142}}.

\bibitem{ref:29} Wang X, Yang K, Geng G, Jiang Q. Convergence enhancement for neural network integrated power system time domain simulation. IEEE Trans Power Syst 2025;40(2):1481--91. \href{https://doi.org/10.1109/tpwrs.2024.3421902}{\mbox{doi:10.1109/}\allowbreak\nolinkurl{tpwrs.2024.3421902}}.

\bibitem{ref:32} Cui H, Li F, Tomsovic K. Hybrid symbolic-numeric framework for power system modeling and analysis. IEEE Trans Power Syst 2021;36(2):1373--84. \href{https://doi.org/10.1109/tpwrs.2020.3017019}{\mbox{doi:10.1109/}\allowbreak\nolinkurl{tpwrs.2020.3017019}}.

\bibitem{ref:metric} Ren HH, Fan MH, Bai YL, Ma XY, Zhao JH. Prediction of spatiotemporal dynamic systems by data-driven reconstruction. Chaos Solitons Fractals 2024;185:115137. \href{https://doi.org/10.1016/j.chaos.2024.115137}{\mbox{doi:10.1016/}\allowbreak\nolinkurl{j.chaos.2024.115137}}.
\end{thebibliography}
\end{document}